\documentclass[10pt,twocolumn]{article}
\usepackage[letterpaper,margin=0.75in,columnsep=0.25in]{geometry}
\usepackage[T1]{fontenc}
\usepackage{lmodern,microtype,graphicx,booktabs,amsmath,amssymb,array}
\usepackage{xcolor}
\usepackage[colorlinks=true,linkcolor=blue!45!black,citecolor=blue!45!black,urlcolor=blue!45!black,breaklinks=true]{hyperref}
\usepackage{listings,placeins}
\title{Practical Acceleration of Personalized Lip-Sync Video Generation:\\A Single-Subject Systems Case Study}
\author{Minquan Gao\\Parallight Inc, San Mateo, CA\\\texttt{mgao@parallight.com}}
\hypersetup{pdftitle={Practical Acceleration of Personalized Lip-Sync Video Generation: A Single-Subject Systems Case Study},pdfauthor={Minquan Gao, Parallight Inc.}}
\date{November 15, 2026}
\begin{document}
\raggedbottom
\maketitle
\begin{abstract}
Personalized diffusion-based lip synchronization can be slow even when the target video lasts only a few minutes. We report a systems case study of a fixed, personally fine-tuned LatentSync~1.6 checkpoint, holding the face resolution at $512\times512$, DDIM sampling at 20 steps, and guidance at 1.0. On a 154.24-second narration with a repeated 42-second source performance, a prepared Mac Studio M2 Ultra pipeline requires 6963.49 seconds. An initial single-H100 SXM pipeline requires 937.14 seconds; selective compilation, posterior-parameter caching, cached geometry with batched restoration, and concurrent final encoding reduce this to 672.27 seconds. The resulting speedups are 10.36$\times$ over the Mac deployment and 1.394$\times$ over the earlier same-class H100 deployment. The cross-platform result combines hardware, numerical mode, and software changes; it is not an algorithm-only speedup. Controlled short trials show that a caching/restoration configuration reproduces all tested raw frames exactly, while the selected combination differs by at most one intensity level in the tested mouth region. Full-output comparisons sample 772 mouth-region frames but do not establish perceptual or synchronization equivalence. Timings include fresh process/model startup and output validation, with a previously built compiler cache, and exclude first deployment, uploads, first-ever compilation, and speech synthesis. This single-subject, single-complete-run study provides an auditable engineering recipe rather than a general benchmark or real-time generation claim.
\end{abstract}

\section{Introduction}
Audio-driven lip synchronization is useful for educational presentations, multilingual delivery, and personally authorized digital avatars. In practice, the time between an approved narration and an exportable video depends on more than the denoising network. Source alignment, autoencoder encoding, face restoration, CPU/GPU transfers, intermediate files, final video encoding, and startup all contribute. Optimizing only a model forward pass can therefore give an incomplete account of user-visible latency.

This study began with a personally fine-tuned LatentSync~1.6 deployment producing a 154.24-second English presentation in approximately 116 minutes on a Mac Studio M2 Ultra. The practical objective was to reduce render time by at least fivefold, and preferably tenfold, while retaining an already accepted sampling configuration and mouth appearance. We investigated existing inference techniques and implementation changes without further training during the acceleration experiments.

The final prepared single-H100 SXM execution finishes in 11 minutes 12 seconds. Its relationship to two baselines is central: the 10.36$\times$ reduction relative to the Mac includes a change of accelerator, backend, numerical mode, and implementation; the additional reduction from 937.14 to 672.27 seconds is a 1.394$\times$ software-configuration improvement within the same GPU class. Neither comparison establishes identical stochastic trajectories across devices.

Our contribution is a bounded systems case study: (i) a practical composition of known acceleration techniques for a personalized lip-sync pipeline, (ii) measured configuration trials that include unsuccessful settings, and (iii) an integrity-checked full-video result with explicit timing and quality limitations. We do not propose a new foundation model, claim a new caching algorithm, or report state-of-the-art benchmark accuracy.

\section{Background and scope}
\paragraph{Latent diffusion and lip synchronization.}
Latent diffusion performs iterative generation in an autoencoder representation rather than directly in image space~\cite{rombach2022}. LatentSync applies audio-conditioned latent diffusion to lip synchronization, with SyncNet supervision and temporal representation alignment in its underlying training method~\cite{li2025}. Our experiments use a pre-existing personalized checkpoint based on the implementation labeled version~1.6. The present work evaluates inference execution, not the effectiveness of its earlier personalization procedure. The checkpoint is identified by hash in Appendix~\ref{sec:manifest}; its local artifact name records a 300-step personalization pilot, but no training improvement is attributed to the inference optimizations.

\paragraph{Reuse of deployed pretrained models.}
In a different application domain, GUIDES~\cite{gao2026guides} augments pretrained robot policies with instructor-derived semantic guidance and targeted fine-tuning. It provides related context for improving an existing model system while retaining prior investment in its learned behavior. Our study addresses a different objective: inference latency in a fixed lip-sync checkpoint, using execution and caching changes rather than additional policy training.

\paragraph{Sampling and feature reuse.}
DDIM provides the sampling framework used here~\cite{song2021}. We retain 20 scheduler steps and the same guidance setting throughout the full-video comparisons. DeepCache reuses high-level diffusion features across denoising steps~\cite{ma2024}; it is already enabled in the Mac baseline and both H100 SXM executions. Its pre-existing benefit must not be counted again as a newly introduced speedup. Our source-frame posterior cache is separate from DeepCache: it reuses deterministic conditioning computations across repeated source frames, while retaining fresh latent sampling.

\paragraph{Numerical and compiler modes.}
FP32 parameter storage does not imply strict FP32 arithmetic on NVIDIA hardware when TF32 is enabled~\cite{pytorchaccuracy}. We keep the UNet and VAE weights in FP32, permit TF32 matrix/convolution execution on CUDA, and do not use UNet/VAE mixed-precision autocast in the selected configuration. The existing image-restoration path uses its original FP16 working dtype. Compilation targets selected pure model modules via \texttt{torch.compile}~\cite{pytorchcompile}; the Python control flow that manages DeepCache remains eager.

\section{Workload and experimental protocol}
\subsection{Fixed workload}
The primary workload is one consenting subject's English announcement. The audio lasts 154.24 seconds. The output contains exactly 3856 frames at 25\,fps, in a $1920\times1080$ landscape frame. Face generation occurs at $512\times512$; 1080p denotes the composited output, not native full-frame diffusion. The input performance is a 42-second, 1050-frame recording with relatively restrained facial motion and visible natural hand gestures. It is extended by alternating forward and reverse playback, preserving the existing source-index mapping. These are prerecorded gestures, not gestures generated from the narration's semantics.

The same personalized model, converted source video, precomputed alignment, conditioning audio, and final narration waveform are reused. Each complete render starts a fresh process and does not resume generated windows. A nominal seed of 1247 is retained. Mac and CUDA initial-noise hashes differ, as expected for different backends; the two H100 SXM full-video runs have matching initial-noise hashes. Matching initial noise alone is not a proof of identical intermediate computations.

\begin{table}[t]
\centering\small
\caption{Fixed inference settings in the complete-video comparison. TF32 is enabled only in the H100 runs.}
\label{tab:settings}
\begin{tabular}{@{}ll@{}}\toprule
Setting & Value\\\midrule
Personalized checkpoint & LatentSync 1.6 SFT pilot\\
Face inference / output & $512^2$ / $1920\times1080$\\
Scheduler / steps & DDIM / 20\\
Guidance / nominal seed & 1.0 / 1247\\
Window length / rate & 16 frames / 25\,fps\\
DeepCache interval / branch & 3 / 0\\
UNet and VAE weights & FP32\\
Mixed-precision autocast & Disabled\\
Source / target duration & 42.00 / 154.24\,s\\\bottomrule
\end{tabular}
\end{table}

\subsection{Systems and timing boundaries}
The local baseline runs on a Mac Studio M2 Ultra with 64\,GB unified memory using the PyTorch MPS backend. It uses VAE slicing and an MPS attention implementation that chunks large attention workloads. CUDA experiments use H100 PCIe or H100 SXM instances with 80\,GB GPU memory. For the reported CUDA environment, the dependency snapshot records PyTorch~2.5.1+cu121, TorchVision~0.20.1+cu121, Triton~3.1.0, Diffusers~0.32.2, and DeepCache~0.1.1. CPU compute threads are set to eight. The previous and selected SXM runs use separate cloud instances; hardware-class matching is not a randomized same-host experiment.

The complete-render timer begins inside a fresh renderer process before input verification and model loading, after Python imports. It includes checkpoint/source hash checks, model loading, audio-feature extraction, source-cache verification, generation, restoration, output encoding, full-output decode validation, and review-image extraction. It excludes instance provisioning, environment installation, uploads, final downloads, and independent speech synthesis. The final run uses a compiler kernel cache populated by the preceding trials. Graph retracing and cache lookup in the new process are timed; first-ever kernel compilation is not included. Precomputed source alignment is also outside the timer. This is a prepared-environment render measurement, not a cold-deployment latency measurement.

\subsection{Configuration trials}
Seven short configurations are evaluated serially on one H100 SXM. In each trial, eight consecutive 16-frame windows are processed, followed by the same eight source/audio window positions again, while random sampling continues. We report the mean duration of the final eight windows, capturing steady-state operation and cache reuse. These correlated windows are not eight independent full-run repetitions. Each configuration has one trial; no confidence intervals or significance tests are warranted.

The baseline uses the earlier SXM-style TF32/DeepCache computation, batched VAE execution, and sequential restoration. Trials add cuDNN autotuning, channels-last convolution weight storage, caching plus batched restoration, compilation, and combinations. The final combination uses channels-last only for UNet convolution weights, leaving VAE weights contiguous. Short-window timings cover model computation and restoration, excluding the trial's saved raw-array files. Complete-video timings additionally include startup, integrity checks, and final encoding.

\section{Implementation}
\begin{figure*}[t]
\centering\includegraphics[width=\textwidth]{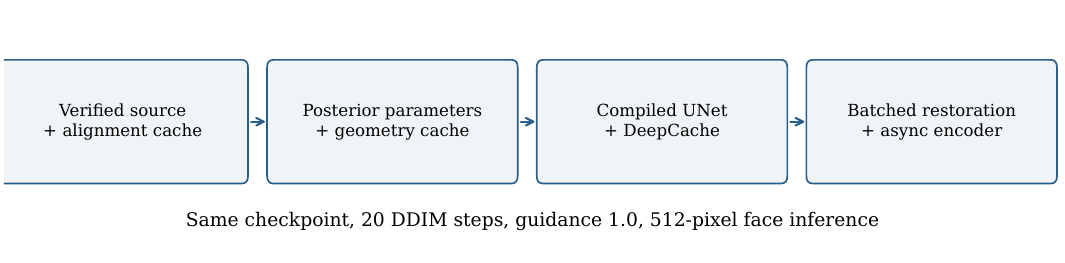}
\caption{Selected pipeline. Source alignment is prepared in advance. Posterior and geometry caches begin empty in each full render. DeepCache remains an eager controller around selectively compiled UNet modules. Final video encoding runs concurrently with subsequent inference windows.}
\label{fig:pipeline}
\end{figure*}

\subsection{Cache posterior parameters, not samples}
Let $x_i^{(r)}$ be aligned source frame $i$, with role $r$ indicating either the masked image or the reference image. An encoder produces diagonal-Gaussian posterior parameters,
\begin{equation}
 (\mu_i^{(r)},\ell_i^{(r)})=E_\phi(x_i^{(r)}),
\end{equation}
where $\ell$ is log variance after the distribution implementation's normal processing. A latent sample at use $k$ is
\begin{equation}
 z_{i,k}^{(r)}=\mu_i^{(r)}+\exp(\ell_i^{(r)}/2)\odot\epsilon_{i,k}^{(r)}.
\end{equation}
Caching $z$ would unintentionally reuse a random realization and alter subsequent random-number consumption. Instead, two role-specific caches store the encoder's posterior-parameter tensors. For repeated frames, the distribution is reconstructed and sampled by the original pipeline in the original call order. The cache performs no random draws. Scaling and shift operations remain in their original positions.

Our implementation uses whole-window misses: if any frame in a conditioning window is absent, it encodes the full window and records previously unseen parameters. Consequently, the full render logs 2112 encoded-frame role misses rather than exactly $2\times1050=2100$. There are 5600 role hits across 7712 frame-role requests. The cache is scoped to one immutable model/source configuration and must be invalidated if source pixels, masks, encoder weights, or numerical settings change. Encoding a frame in a different batch can introduce small floating-point differences, so semantic equivalence is tested empirically rather than assumed to imply universal bitwise equivalence.

\subsection{Cache geometry and batch restoration}
Face restoration includes inverse-affine geometry, warped masks, erosion, smoothing, image warping, and compositing. The affine transform and soft blending masks depend on the source frame, not on the newly generated mouth image. We cache these tensors by source-frame identity and retain the original operations and working dtype. The implementation still resizes and warps each generated face, but executes the image operations in batches.

All 1050 source frames in this workload have the same aligned face dimensions, $560\times420$. The optimized path asserts equal sizes within a batch; it is not a general variable-size restoration implementation. The full render records 1050 geometry misses and 2806 hits. Cached full-frame masks consume additional GPU memory; an unbounded version would be inappropriate for arbitrary-length source footage. A production implementation should use a bounded cache or exploit the support of the face region.

\subsection{Selective compilation and layout}
The selected implementation compiles \texttt{ResnetBlock3D}, \texttt{Transformer3DModel}, and \texttt{TemporalTransformer3DModel} forward computations with \texttt{fullgraph=False} and \texttt{dynamic=False}. Compilation is installed before enabling DeepCache wrappers. Compiling the pure modules avoids requiring the cache controller's Python state to become part of a monolithic graph. Convolution layers in the UNet are stored in channels-last format; the VAE retains contiguous weights because the all-model channels-last trial was slower.

The 20 scheduler steps and DeepCache refresh pattern remain fixed. Each full render records 4820 UNet calls and 1687 computed mid-block calls: 20 and seven per each of 241 windows, respectively. This instrumentation checks that the result is not obtained by silently reducing denoising steps or changing the cache interval. It is an execution-count invariant, not a complete numerical-correctness proof.

\subsection{Overlap encoding with inference}
The earlier renderer writes raw RGB windows into NUT containers and encodes the final video after inference. At 1080p, 3856 RGB frames correspond to approximately 24\,GB of uncompressed image data. The selected renderer sends generated frames through a bounded asynchronous queue into a continuous FFmpeg encoder. GPU inference on the next window can overlap CPU encoding of the previous window. Backpressure limits the number of outstanding windows.

The final settings remain libx264, \texttt{fast}, CRF~16, YUV420p, and AAC at 128\,kb/s. Output frame timestamps are reconstructed at 25\,fps. This removes intermediate raw-video disk traffic and much of the final encoding tail. The continuous-output experiment does not support window-level resumability: interrupted outputs must be regenerated. Its lower latency therefore comes with a concrete operational tradeoff.

\section{Results}
\begin{figure*}[t]
\centering\includegraphics[width=\textwidth]{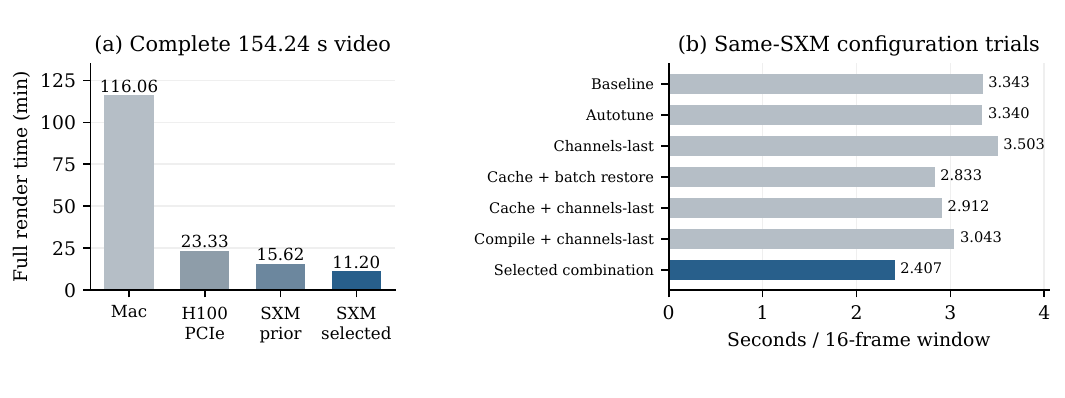}
\caption{Measured latency. (a) One successful full render per configuration; accelerator/backend differences contribute to the Mac-to-H100 gap. (b) Means over the final eight windows of one 16-window trial per configuration. Channels-last in the non-selected variants applies to both UNet and VAE; the selected combination leaves the VAE contiguous. These trials are a configuration screen, not a factorial attribution of independent gains.}
\label{fig:performance}
\end{figure*}

\subsection{Complete-video latency}
Table~\ref{tab:full} reports all successful full renders used in the comparison. The selected single-H100 SXM run requires 672.27 seconds, compared with 6963.49 seconds on the Mac and 937.14 seconds for the earlier SXM pipeline. Thus,
\begin{align}
 S_{\mathrm{cross}} &=6963.49/672.27=10.358,\\
 S_{\mathrm{SXM}} &=937.14/672.27=1.394.
\end{align}
The selected configuration reduces wall time by 90.35\% relative to the Mac and 28.26\% relative to the prior SXM run. These are observations for this workload, not guarantees for other subjects, lengths, or machines.

\begin{table}[t]
\centering\small
\caption{Successful full-video renders. $n=1$ per row; output duration 154.24\,s. RTF is wall time divided by output duration (lower is better).}
\label{tab:full}
\begin{tabular}{@{}lrrr@{}}\toprule
System / pipeline & Wall (s) & RTF & Speedup$^\dagger$\\\midrule
Mac M2 Ultra & 6963.49 &45.15&1.00\\
H100 PCIe, prior &1399.61&9.07&4.98\\
H100 SXM, prior &937.14&6.08&7.43\\
H100 SXM, selected &\textbf{672.27}&\textbf{4.36}&\textbf{10.36}\\\bottomrule
\multicolumn{4}{@{}l}{\footnotesize $^\dagger$Relative to the Mac deployment.}
\end{tabular}
\end{table}

The output-to-wall-time rate is $154.24/672.27\approx0.229$ seconds of video per second. The system is not real time. Linear normalization gives approximately 262 seconds per output minute or 13.77 minutes of video per wall-clock hour; these are derived rates, not independently measured workloads or multi-user throughput. No concurrent-request capacity is established.

\subsection{Where the time changes}
The previous SXM run spends 539.60 seconds in denoising and 818.17 seconds in the broader model-and-restoration region. The selected run spends 451.81 and 645.57 seconds in the corresponding regions. Denoising therefore decreases by 16.27\%; model-and-restoration time decreases by 21.10\%. The difference between total render time and the summed model/restoration regions changes from 118.97 to 26.70 seconds. This residual includes startup, checks, output work, and overlap effects; it should not be labeled pure encoding time. Denoising is a subset of model/restoration time; the two regions must not be added.

In the controlled trials, the baseline averages 3.343 seconds per window. Autotuning alone gives 3.340 seconds, an immaterial change. Applying channels-last to both UNet and VAE gives 3.503 seconds, a regression. Caching plus batched restoration gives 2.833 seconds. Compilation with the all-model layout averages 3.043 seconds, despite reducing denoising from approximately 2.234 to 1.818 seconds. The selected combination averages 2.407 seconds: encode 0.038, denoise 1.812, decode 0.338, and restore 0.218 seconds. The trial intentionally exercises cache hits; first-use full-video windows are slower and are included in the complete-render result.

\begin{figure*}[t]
\centering\includegraphics[width=\textwidth]{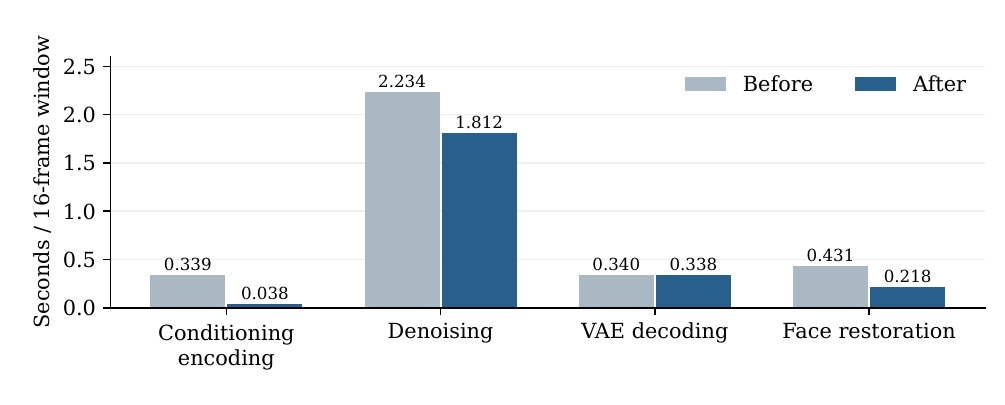}
\caption{Before/after component timing on the same H100 SXM in the short configuration trials. Before is the baseline configuration; after is the selected combination. Values are means over the final eight windows, which repeat the first eight source/audio positions and exercise cache hits. Cache/batched restoration primarily affect conditioning encoding and restoration, while compilation and the selected layout reduce denoising time. These are correlated within-trial means, not independent repetitions; encoding/I/O outside the model region is excluded.}
\label{fig:stages}
\end{figure*}
Figure~\ref{fig:stages} isolates the recorded stage regions for the before/after trial comparison. It is complementary to the full-render measurement: a reused source frame can avoid encoding, but first-use frames in the complete video still incur that work.

\subsection{Compilation, memory, and cost}
The compilation trial's first window takes 78.49 seconds, compared with its 3.043-second steady-state mean. The difference of approximately 75 seconds is a useful indication of cold-start overhead, but is not an isolated compiler-only timer. A later combined trial using the populated cache has a first-window time of 19.41 seconds, demonstrating that cached kernels do not eliminate process startup/tracing costs. A fresh-deployment 10$\times$ claim is therefore unsupported.

The selected renderer's sampled CUDA memory peak is 16.77\,GiB allocated and 42.85\,GiB reserved, versus approximately 8.80 and 32.76\,GiB for the prior SXM run. These are periodically sampled values, not guaranteed allocator maxima. Host RSS peaks near 9.86\,GiB and no increase in system swap is observed. The higher reservation does not by itself establish whether two concurrent requests fit or run efficiently.

The six cloud-instance rounds in the recorded investigation, including an unusable initialization attempt and a failed export, sum to an estimated US\$13.79. The continuation from the 7.43$\times$ result costs approximately US\$3.84. Estimates use quoted hourly rates and launch-to-termination-confirmation intervals; they include setup and upload time, exclude taxes and local energy costs, and are not invoice totals or per-video production prices.

\section{Output integrity and numerical agreement}
\subsection{Structural checks}
The selected full output passes frame-count, frame-rate, dimension, audio-duration, video-duration, and complete FFmpeg decode checks. It contains 3856 frames at 25\,fps; both streams last 154.24 seconds. The downloaded video hash matches the renderer's recorded hash. Model and input hashes are checked before inference. These checks are necessary because an incomplete output can otherwise appear artificially fast.

\subsection{Short-trial agreement}
For each optimized trial, saved raw RGB arrays are compared with the same-CUDA baseline at matching window positions and nominal random trajectory. For the cache/restoration-only configuration, all 16 full-array hashes match the baseline exactly. For the selected combined configuration, the maximum absolute difference in the fixed mouth/chin region is one 8-bit intensity level; its worst per-window mouth PSNR is 71.83\,dB. The initial-noise hash matches across these trials. Exact agreement for one configuration and small errors for another do not establish a general bitwise guarantee.

\subsection{Full-output comparison}
\begin{figure*}[t]
\centering\includegraphics[width=\textwidth]{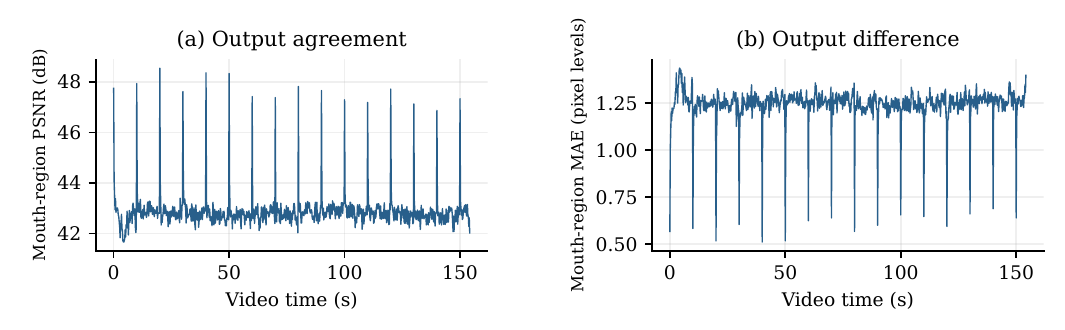}
\caption{Output agreement against the previous H100 SXM video at 772 positions sampled every five frames (0.2\,s). Metrics are computed on decoded, separately H.264-encoded outputs in the fixed mouth/chin rectangle. They measure implementation/output differences, not lip-sync quality or fidelity to ground truth.}
\label{fig:agreement}
\end{figure*}
The full-video comparison uses the previously accepted H100 SXM output as a reference. A fixed rectangle $x\in[800,1130)$, $y\in[365,610)$ in the 1080p frame covers the mouth/chin neighborhood. Every fifth frame is sampled, yielding 772 paired observations. We compute MAE over the region's RGB intensities and
\begin{equation}
 \mathrm{PSNR}=10\log_{10}\frac{255^2}{\mathrm{MSE}}.
\end{equation}
The median per-frame PSNR is 42.78\,dB and the minimum is 41.65\,dB. Median MAE is 1.253 intensity levels and the maximum per-frame MAE is 1.435. Separately encoded H.264 outputs include codec differences; these numbers cannot be substituted for the raw-array comparison. A fixed rectangle is also not a tracked lip contour and contains surrounding skin and background pixels.

Paired stills at 1, 90, and 153 seconds were inspected, and a 30-second side-by-side clip was assembled from the beginning, middle, and end. These procedures support a narrow observation of close output appearance. They are not a blinded user study, full continuous human assessment, or an objective audio--visual synchronization test. We did not compute SyncNet, temporal landmark error, or a learned perceptual metric, and we do not claim unchanged perceptual quality or improved lip-sync accuracy.

\begin{figure*}[p]
\centering\includegraphics[width=0.84\textwidth]{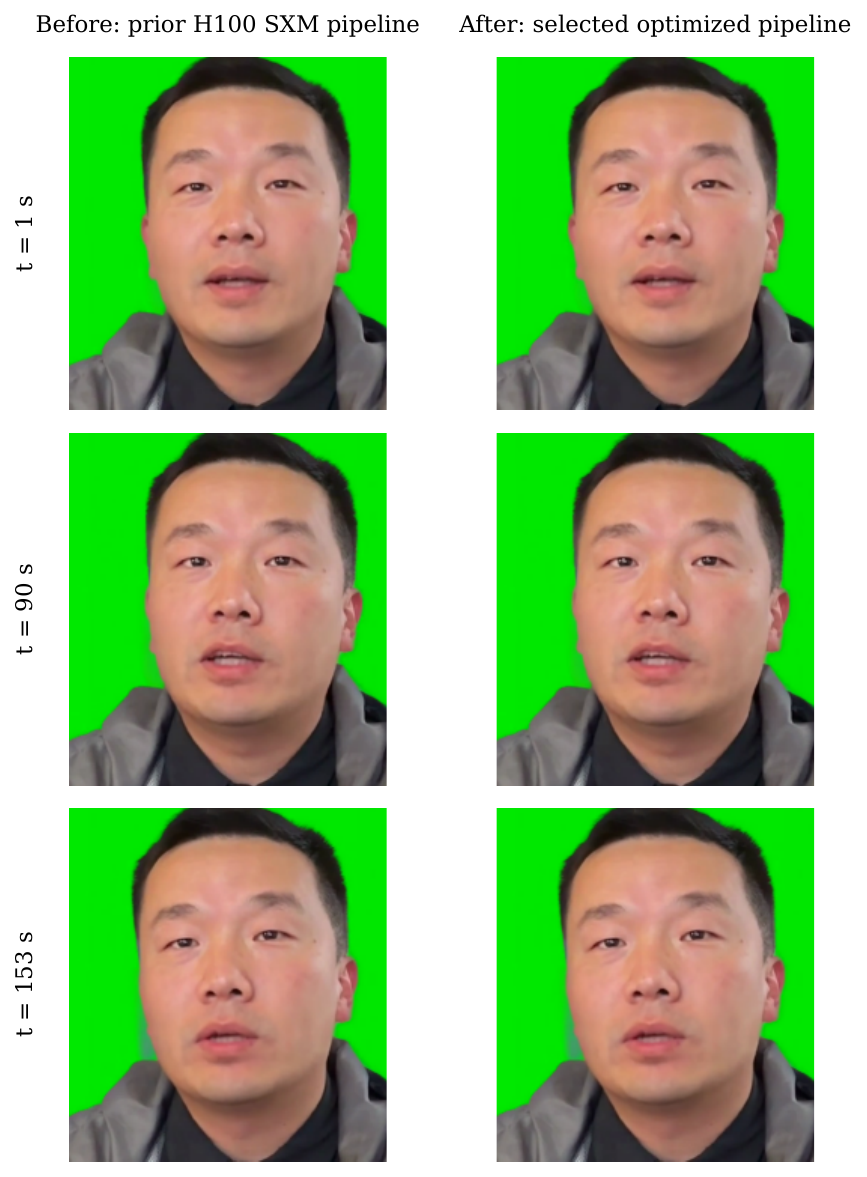}
\caption{Decoded face crops before (left) and after (right) the final optimization, at fixed timestamps of 1, 90, and 153 seconds, corresponding to frames 25, 2250, and 3825. Before is the prior H100 SXM pipeline (937.14\,s); after is the selected H100 SXM pipeline (672.27\,s). The crop is $x\in[735,1185)$, $y\in[150,650)$ in the 1080p output. Crops are taken from the actual final videos, without retouching or face enhancement. The timestamps were previously inspected and are representative samples rather than a systematic perceptual evaluation. The subject is the author, who requested their inclusion in this manuscript.}
\label{fig:faces}
\end{figure*}
\begin{figure*}[p]
\centering\includegraphics[width=\textwidth]{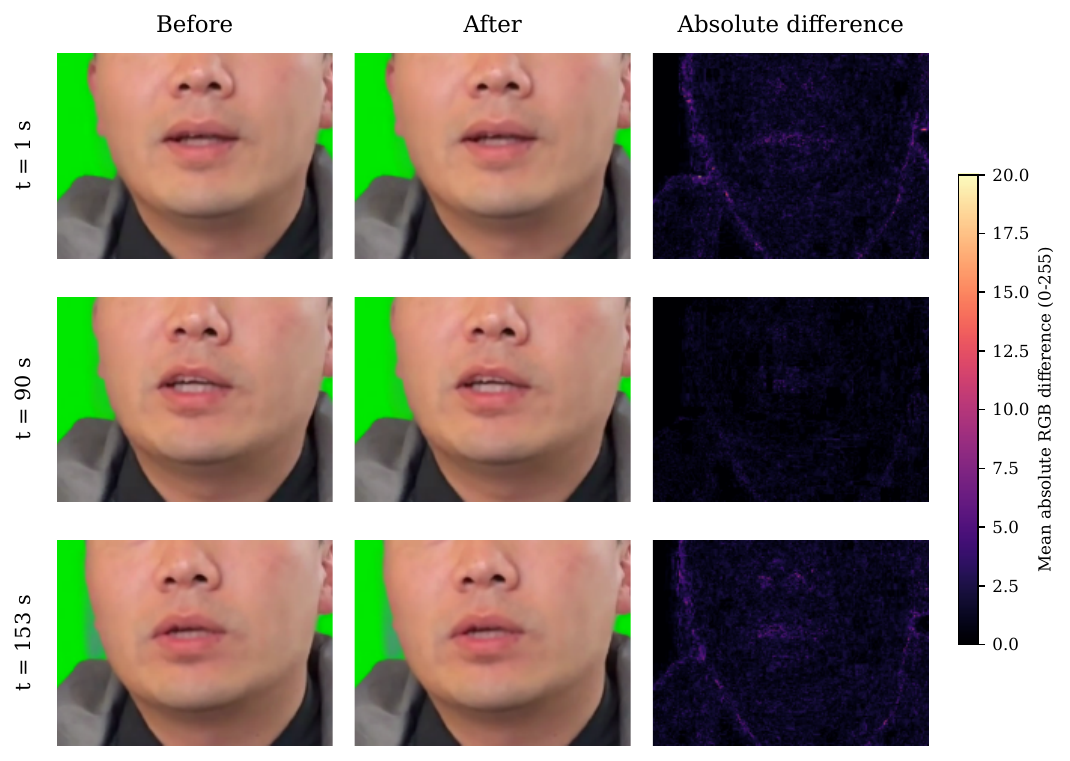}
\caption{Mouth/chin close-ups and difference maps at the same timestamps as Figure~\ref{fig:faces}. Left: prior H100 SXM output. Middle: selected optimized output. Right: mean absolute RGB-channel difference per pixel, with a common 0--20 intensity-level color scale (pixel range 0--255). Each crop is $x\in[800,1130)$, $y\in[365,610)$. The scale is fixed across all three panels; it is not independently normalized to emphasize each sample. Differences include separate H.264 encoding and cannot be interpreted as synchronization error or as a comparison with real-video ground truth.}
\label{fig:mouths}
\end{figure*}
Figures~\ref{fig:faces} and~\ref{fig:mouths} add directly inspectable before/after evidence to the numerical agreement measurements. They show the previous and selected CUDA outputs, not a claim of pixel identity between the Mac and CUDA backends. The ancillary package includes the selected decoded crops and a script that regenerates these figures and their ROI measurements.

\section{Failure analysis and portability}
\paragraph{Timestamp integrity.}
An early raw-NUT intermediate implementation produced only 3618 video frames (144.72\,s) while retaining the 154.24-second audio track. It is excluded from the successful timing results. Segment duration handling was corrected, explicit 25\,fps output timestamps were used, and a 32-frame/1.28-second smoke test preceded full reruns. The final continuous stream avoids segment concatenation, but retains the same full-output checks. Export correctness is a performance-measurement requirement, not merely a presentation detail.

\paragraph{Mac memory pressure.}
An exploratory Mac attention-budget increase from 256 to 1024\,MiB took 322.12 seconds for 1.92 seconds of video and coincided with approximately 37.97\,GiB of system-wide swap growth. This confounded run does not establish the larger budget's isolated effect and was rejected as a speed candidate. Source/posterior caching and overlapping encoding are potentially portable to MPS, but the selected CUDA/Triton compilation and TF32 path cannot simply be transferred. No optimized-Mac speedup is reported here.

\paragraph{Cloud initialization.}
One newly allocated H100 instance returned CUDA error~802 while the fabric status remained uninitialized. No inference measurements from that instance are used. It was released and replaced; the retry path checked CUDA initialization before uploading the checkpoint. All six experiment instances were confirmed terminated. Infrastructure failures and their costs remain part of the investigation record, not successful-model runtime evidence.

\section{Limitations and reproducibility}
The principal limitation is scope: one subject, one personalized checkpoint, one narration, one source performance, and one successful full render per configuration. Repeated windows in a short trial do not replace independent trials. There are no uncertainty estimates, randomized host assignments, thermal-control studies, power measurements, or statistical tests. The investigation selected configurations using the same workload later used for the full render, so there is no held-out performance or quality evaluation.

The repeated-source design favors deterministic conditioning caches. A video whose source frames never repeat would still pay cache-insertion costs while gaining few hits. Variable face geometry needs additional batching logic, and full-frame geometry masks require bounded memory management for larger sources. Compilation-cache behavior depends on compatible software, GPU architecture, tensor shapes, and graph guards; archiving a cache does not guarantee that it loads on a different host.

The existing personalized checkpoint and complete recordings remain private; selected decoded-output still crops are included with this manuscript. The accompanying ancillary files contain sanitized numerical measurements, dependency versions, the new cache/restoration module, and a report-verification script. Apart from those selected still crops, they do not contain model weights, speech recordings, full source footage, or a complete standalone redistribution of the modified upstream runtime. Therefore the package supports arithmetic and figure reproduction, while end-to-end media reproduction requires access to equivalent authorized inputs and the model implementation. Upstream model/code attribution and applicable licenses remain in force; this work does not assert ownership of the underlying pretrained models.

For a stronger follow-up evaluation, independent full runs should be repeated across several subjects and source lengths, with both repeated and non-repeated footage. Cold deployment, first compilation, prepared-process startup, and steady state should be timed separately. Quality evaluation should include synchronization, temporal stability, and a blinded naturalness study. Multi-request throughput and Mac optimization remain separate untested questions.

\section{Conclusion}
For a fixed personalized LatentSync workload, practical acceleration comes from coordinating compiler choices, deterministic conditioning reuse, restoration, and video I/O. A prepared single-H100 SXM renderer generates a complete 154.24-second video in 672.27 seconds, compared with 937.14 seconds for the earlier SXM pipeline and 6963.49 seconds for the Mac deployment. The resulting 1.394$\times$ same-class-GPU improvement and 10.36$\times$ cross-deployment improvement preserve the chosen resolution, step count, guidance, and model weights. The evidence supports a useful workload-specific systems result; broader performance, perceptual equivalence, and real-time capability require additional experiments.

\paragraph{AI assistance.}
AI coding assistants were used to implement and execute experiments, analyze logs, and draft this manuscript. Reported measurements are linked to recorded artifacts. Responsibility for verification, interpretation, authorship, and any submission rests with the human author.

\appendix
\section{Artifact identifiers and audit procedure}\label{sec:manifest}
The measurement file records full hashes for the model, initial noise, and complete videos. The common model SHA-256 is split below for readability:
\begin{quote}\footnotesize\ttfamily
20e48fa7ac4fd821dffc1bb81d224cc5a\\
570713d8bc8594d0f2a3c166f6374f2
\end{quote}
The selected output SHA-256 is:
\begin{quote}\footnotesize\ttfamily
cfd86281fd7e98b33fb786cecdabdc41ab\\
1e6b3081494cb397fbfca521632950
\end{quote}
Hashes identify local experiment artifacts; they are not public download addresses. The ancillary numerical file removes account credentials, cloud instance identifiers, absolute user paths, and full private recordings. It includes only the selected facial still crops used in the visual comparison figures. The verification script recomputes headline ratios, checks the shared model hash, compares full-run noise hashes within CUDA, and verifies the per-configuration window counts. It requires no GPU and does not regenerate videos.

\subsection{Reference execution recipe}
The following pseudocode documents the selected execution order, including the random sampling that a posterior cache must preserve:
\begin{lstlisting}
load verified FP32 UNet and VAE
allow TF32; keep autocast disabled
convert UNet conv weights to channels_last
compile pure UNet module forwards
enable DeepCache(interval=3, branch=0)
extract fixed audio features; set RNG state
load and verify source alignment cache
construct forward/reverse source index map
initialize both posterior caches empty
initialize geometry cache empty
open continuous final-video encoder
for each 16-frame output window:
    for role in [masked, reference]:
        obtain posterior parameters by source IDs
        sample using original RNG and call order
    run 20 DDIM steps with DeepCache
    decode generated face latents
    resize and warp generated faces in batch
    composite with cached geometry masks
    enqueue RGB frames for final encoding
wait for bounded encoder queue to finish
check frames, fps, dimensions, AV durations
fully decode output; record SHA-256
\end{lstlisting}
A downstream implementation must also retain the pipeline's latent scaling, masks, noise construction, and audio conditioning. This pseudocode is not a replacement for the upstream inference code.

\end{document}